\documentclass[a4paper,american,floatfix,pdftex,superscriptaddress,twoside,%
aip,jcp,%
reprint,
]{revtex4-2}%

\usepackage[T1]{fontenc}
\usepackage{multirow}
\usepackage{graphicx}
\usepackage[utf8]{inputenc}
\usepackage{hyperref, hypernat}
\usepackage{amsmath}
\usepackage[normalem]{ulem}
\usepackage{color}
\usepackage{todonotes}
\usepackage{amssymb}
\usepackage{xstring}

\usepackage{booktabs}
\usepackage{siunitx}

\graphicspath{{./figures/}} 
\usepackage{tabularx}
\usepackage{longtable}
\usepackage{booktabs}
\usepackage{xcolor} 

\usepackage[boxed]{algorithm2e}
\usepackage[frozencache=true,cachedir=.]{minted} 

\newcommand{\refcite}[1]{%
  \IfSubStr{#1}{,}{Refs.~\onlinecite{#1}}{Ref.~\onlinecite{#1}}%
}

\newcommand{\theochem}{\affiliation{Institute for Theoretical Chemistry, University of Stuttgart, Pfaffenwaldring 55, 70569 Stuttgart, Germany}}%

\newcommand{\ayemail}{\email[Author to whom correspondence should be addressed:~]{andrey.yachmenev@theochem.uni-stuttgart.de}}%
\newcommand{\gremail}{\email[Email:~]{guntram.rauhut@theochem.uni-stuttgart.de}}%

\begin{document}

\title{Automated sum-of-products construction of rovibrational kinetic energy operators in curvilinear coordinates without Taylor expansion, multidimensional fitting, or symbolic algebra}

\author{Andrey Yachmenev}\ayemail\theochem %
\author{Guntram Rauhut}\gremail\theochem

\begin{abstract}
Accurate variational calculations of rovibrational spectra benefit greatly from Hamiltonians in sum-of-products (SOP) form, which reduce multidimensional matrix elements to sums of products of one-dimensional integrals.
Existing approaches for constructing SOP kinetic energy operators include Taylor expansions based on automatic differentiation, least-squares fitting, and symbolic derivation followed by conversion to  separable form.
Here, we introduce an alternative method that propagates SOP objects directly through the coordinate transformations defining the molecular internal coordinates.
Exact SOP arithmetic yields vibrational, rovibrational, and rotational $G$-matrices directly in a form suitable for variational calculations, without explicit symbolic derivation or multidimensional fitting.
The resulting SOPs can be truncated exactly to $N$-mode form and allow coordinate singularities to be traced  explicitly as analytical factors.
The framework also provides a natural route for combining exact rule-based SOP propagation with low-rank fitting when intermediate quantities do not admit finite separable representations.
Numerical examples demonstrate the accuracy of the method for several molecular systems.
The implementation is available at \url{https://github.com/robochimps/keosop}.
\end{abstract}

\date{\today}

\maketitle

\section{Introduction}

Accurate variational calculations of molecular rovibrational spectra depend on three closely related factors: the quality of the potential energy surface (PES), convergence of the basis set, and efficient evaluation of Hamiltonian matrix elements.\cite{Bowman_Book}
The last is greatly simplified when the Hamiltonian has a sum-of-products (SOP) form~\cite{Bodi_JCP25_1117,Schneider_JCP160_2024,Bader_PCCP26_2024, Worth_CompPhysComm248_2020, Yachmenev_JCP143_2015, Wang_JPCA119_2015, Yurchenko_JMolSpec245_2007, Beck_PhysRep324_2000}.
For a direct-product basis, multidimensional matrix elements can efficiently be calculated as sums of products of one-dimensional integrals, provided that the number of SOP terms remains reasonable.

The choice of coordinates affects both the representation of the PES and basis set convergence of the nuclear motion calculations.\cite{Schneider_JCP161_2024}
For floppy molecules, curvilinear coordinates, such as valence coordinates, often provide a more compact representation of the PES than rectilinear coordinates and can reduce the number of electronic-structure calculations required for its construction.
They can also improve basis set convergence, particularly for highly excited states and large-amplitude vibrations.
The price is a more complicated kinetic energy operator (KEO).
Methods for deriving KEOs in different coordinate systems have been described in the literature~\cite{Schneider_JCP160_2024, Mtyus_JCP130_2009, Lauvergnat_JCP116_2002, Wang_JCP113_2000, Pesonen_JCP112_2000, Frederick_JCP111_1999, Chapuisat_MolPhys72_1991, Sorensen_1979, Nauts_MolPhys55_1985, Wilson_book_1980, Meyer_JCP49_1968}.

Several strategies have been developed to cast the resulting operators into a form suitable for efficient numerical calculations.
The KEO may be evaluated on a multidimensional grid and fitted to an SOP representation~\cite{Schroeder_JCP_152_2020, Schroeder_JCP147_2017, Ziegler_JCP144_2016, Sadri_JCP141_2014}, much as is commonly done for a PES.
Alternatively, it may be expanded in Taylor series about one or more reference geometries, with derivatives obtained numerically~\cite{Bader_JCP159_2023, Yurchenko_JMolSpec245_2007} or by automatic differentiation~\cite{Yachmenev_JCP163_2025, Yachmenev_JCP143_2015}.
Closed-form KEOs in SOP form are available for polyspherical coordinates~\cite{Ndong_JCP139_2013, Ndong_JCP136_2012, Gatti_PhysRep484_2009, Chapuisat_PRA45_1992}.
A more general route is symbolic derivation followed by conversion of the resulting expressions to SOP form, an approach used in MCTDH~\cite{Evenhuis_JCP127_2007, MCTDH_Book, Beck_PhysRep324_2000}, Quantics~\cite{Worth_CompPhysComm248_2020}, MidasCpp~\cite{Christiansen2022MidasCpp}, and, more recently, TROVE~\cite{Smola_JCP165_2026}. 
Symbolic derivation can also be combined with Taylor expansions of the nonseparable contributions to the KEO, yielding a hybrid representation~\cite{Evenhuis_JCP127_2007}.

Symbolic derivation has clear advantages when high numerical accuracy is required.
It avoids truncation of a Taylor expansion, requires neither multidimensional sampling nor fitting of the KEO.
Its accuracy is therefore not determined by a fitting basis or by the extent and density of a multidimensional grid.
It also avoids the need to fit functions over a full rectangular product domain~\cite{Ziegler_JCP144_2016}, where several coordinates simultaneously approaching their grid limits can produce operators values lying outside the energetically accessible region.

The difficulty is often not the derivation, but conversion of the resulting expressions into a compact separable form.
Symbolic KEO expressions can become large, which may obscure their underlying separable structure.\cite{Colwell_MP101_4}
They must therefore be reorganized into a compact form suitable for evaluating matrix elements.
MCTDH, Quantics, and MidasCpp construct such operators from libraries of elementary one-dimensional functions.
More recently, the SPAR approach developed for TROVE~\cite{Smola_JCP165_2026} similarly represents analytically derived KEOs in terms of elementary one-dimensional functions and a mapping that assembles the multidimensional operator.

Inspired in part by SPAR, here we take a different route.
Rather than deriving the KEO analytically and converting it to SOP form afterwards, we construct it in SOP representation from the outset.
Internal coordinates are represented by SOP objects and propagated through the internal-to-Cartesian transformation using an algebra that preserves separability.
Reverse-mode automatic differentiation\cite{AD_Book} (AD) of the Cartesian-to-internal transformation provides the derivatives required for the $G$-matrix, with geometric quantities retained in separable forms whenever possible. 
The result is a direct numerical SOP representation of the vibrational, rovibrational, and rotational $G$-matrices as well as pseudopotential, obtained without explicit symbolic KEO expressions or evaluation on a multidimensional grid.
The $G$-matrices are numerically exact, whereas the derivatives required to evaluate the pseudopotential are obtained by combining analytical multidimensional differentiation with one-dimensional finite differences.
The resulting operators can be used directly in matrix element calculations or stored in a portable format for use by other programs.

The SOP representation can also be converted directly to a truncated \emph{N}-mode form,\cite{Bowman_MP106_2145} reducing the dimensionality of individual terms and potentially the cost of subsequent variational calculations.
An experimental extension allows SOP propagation while retaining known coordinate singularities as explicit analytical factors and representing the regular parts numerically.

Symbolic methods excel at global simplification and the identification of singular factors.
Our approach offers a complementary route to KEOs, using local trigonometric and geometric identities and protected singular factors during numerical SOP propagation.
These rules help preserve separability without constructing the complete symbolic operator.
The framework could be extended by combining exact SOP propagation with local low-rank approximations for intermediate functions that cannot be represented within the supported exact algebra.

The present implementation has been tested on systems containing up to ten atoms.
Its computational cost depends on the coordinate system and the growth of intermediate SOP expressions.
For larger systems, the memory required for term construction and simplification may limit practical applicability, even when an exact finite SOP representation exists.
The method is implemented in the open-source Python package \texttt{keosop} at \url{https://github.com/robochimps/keosop}, which includes interactive examples and numerical validation.

\section{Method}

In this work, we adopt the $3N-6$ formulation, using $M=3N-6$ internal coordinates and three rotational coordinates.
Linear configurations correspond to coordinate singularities in this representation~\cite{Yurchenko_JCP153_2020,Chubb_JCP149_2018}.
The general form of the rovibrational KEO is given by
\begin{align*}
\hat{T} = \frac{1}{2}\sum_{\lambda,\mu=1}^{M+6}p_\lambda^\dagger G_{\lambda\mu}(\mathbf{q})p_\mu + U(\mathbf{q}),
\end{align*}
where $p_{\lambda=1\ldots M+6}=\{-i\hbar\partial/\partial q_1,\ldots,-i\hbar\partial/\partial q_M$, $\hat{J}_x$, $\hat{J}_y$, $\hat{J}_z$,$-i\hbar\partial/\partial X_\text{cm}$, $-i\hbar\partial/\partial Y_\text{cm}$, $-i\hbar\partial/\partial Z_\text{cm}\}$ are the momentum operators conjugate to the $M$ vibrational coordinates $\mathbf{q}=(q_1,\ldots,q_{M})$, three Cartesian components of the rotational angular momentum operator $\mathbf{J}$, and three Cartesian momentum operators of the overall translation.
The diagonal blocks of the kinetic-energy $G$-matrix
\begin{align*}
\mathbf G^{(\mathrm{vib})}&=G_{1\ldots M, 1\ldots M}, \\
\mathbf G^{(\mathrm{rot})}&=G_{M+1\ldots M+3,M+1\ldots M+3}, \\
\mathbf G^{(\mathrm{trans})}&=G_{M+4\ldots M+6,M+4\ldots M+6},
\end{align*}
describe vibrational, rotational, and translational motion, respectively.
The off-diagonal block $\mathbf G^{(\mathrm{rovib})}=G_{1\ldots M,M+1\ldots M+3}$ describes rotation-vibration coupling.
We adopt the normalization with vibrational volume element $d\tau=dq_1\cdots dq_M$, with $U$ denoting the corresponding pseudopotential.

We first introduce the main ideas of the method for the vibrational part of the KEO and extend it to molecular rotations in \autoref{sec:rotations}.

For a molecule of $N$ atoms with Cartesian coordinates $\mathbf{r}=(x_1,y_1,z_1,x_2,\dots,z_N)$ and $M=3N-6$ vibrational coordinates $\mathbf{q}$, the vibrational kinetic-energy $G$-matrix is given by
\begin{align}\label{eq:gmat}
    G_{\lambda\mu}^\text{(vib)}=\sum_i^{N}\frac{1}{m_i}\sum_{\alpha=x,y,z}s^{(\text{vib})}_{\lambda,i\alpha} s^{(\text{vib})}_{\mu,i\alpha},
\end{align}
where
\begin{align}\label{eq:svib}
    s^{(\text{vib})}_{\lambda,i\alpha} = \frac{\partial q_\lambda}{\partial r_{i\alpha}},
\end{align}
$r_{i\alpha}$ is the Cartesian component $\alpha=x,y,z$ of the position of atom $i$ and $m_i$ is its mass.
An important property of~\eqref{eq:gmat} is that, once the derivatives $s^{(\text{vib})}_{\lambda,i\alpha}$ are available in SOP form, the $G$-matrix elements can be constructed using only sums and products, both of which preserve the SOP structure.
We therefore seek the derivatives $s^{(\text{vib})}_{\lambda,i\alpha}$ and each $G_{\lambda\mu}^\text{(vib)}$ matrix element in a separable form
\begin{align}\label{eq:gmat_SOP}
G_{\lambda\mu}^\text{(vib)}(q_1,\dots,q_M)=\sum_{t}^{N_t}g_{t,\lambda\mu}^{(1)}(q_1)\dots g_{t,\lambda\mu}^{(M)}(q_M),
\end{align}
where the one-dimensional functions $g_{t,\lambda\mu}^{(k)}(q_k)$ are represented numerically by their values on one-dimensional grids, rather than by explicit analytical expressions.
These functions are generated automatically by propagating SOP objects through the computational graphs that define the coordinate transformations.
The full multidimensional direct-product grid is never constructed.

The derivatives in~\eqref{eq:gmat} are generated in two main passes, which are described in detail in \autoref{sec:passI} and \autoref{sec:passII}.
The user supplies transformations from internal to Cartesian coordinates and back,
\begin{align}\label{eq:fx_fq}
F_X(\mathbf{q})\rightarrow \mathbf{r}, \qquad F_Q(\mathbf{r})\rightarrow \mathbf{q},
\end{align}
together with a one-dimensional grid for each internal coordinate $q_k$.
These grids may, for example, contain Gaussian quadrature points used subsequently to evaluate matrix elements in a chosen basis.
Both transformations must be smooth and mutually consistent on the chosen coordinate domain.
The user must therefore adopt consistent branch conventions for angular and other multivalued functions, together with a consistent definition of the body-fixed embedding.

In the first pass, the Cartesian coordinates are constructed as functions of the internal coordinates by propagating SOP objects through the computational graph of $F_X(\mathbf{q})$.
This provides an SOP representation $r_{i\alpha}^\text{(SOP)}(q_1,\dots,q_M)$ for every Cartesian coordinate.

In the second pass, the derivatives $s^{(\text{vib})}_{\lambda,i\alpha}$ are obtained by reverse-mode differentiation through the computational graph of the Cartesian-to-internal transformation $F_Q(\mathbf{r})$.
The resulting derivative expressions generally depend on both the Cartesian coordinates and intermediate quantities in the graph.
To obtain an efficient SOP representation, the local reverse-differentiation rules are therefore chosen to reuse known geometric quantities whenever possible.
In particular, an intermediate quantity that can be identified with an internal coordinate is expressed directly in terms of the corresponding $q_k$, rather than expanded into its Cartesian definition.
Consequently, geometric quantities such as bond lengths, angles, and dihedral angles appearing in the local derivative expressions can be represented directly as one-dimensional functions on the corresponding internal-coordinate grids.
Such geometry-aware differentiation is central to preserving separable structures.

The resulting derivative expressions are evaluated by substituting the SOP representations of the Cartesian coordinates obtained in the first pass.
The vibrational $G$-matrix elements then follow directly from~\eqref{eq:gmat} using standard SOP arithmetic.

In principle, the transformation $F_X(\mathbf{q})$ alone is sufficient.
One could differentiate the Cartesian coordinates with respect to the internal and rotational coordinates and obtain the inverse derivatives required in~\eqref{eq:gmat} by inverting the full $M+3$ coordinate-transformation Jacobian.
However, general matrix inversion does not necessarily preserve separability and may yield inverse derivatives that cannot be expressed in SOP form.
To preserve the separable structure, we obtain the vibrational derivatives directly from the Cartesian-to-internal transformation $F_Q(\mathbf{r})$. 

For the rotational part of the KEO, discussed in~\autoref{sec:rotations}, we instead follow the approach of Sørensen~\cite{Sorensen_1979}, for which only a geometry-dependent $3\times 3$ matrix must be inverted.
Its inverse introduces the reciprocal of the matrix determinant, whose exact finite SOP representation is not guaranteed in general.
For all standard coordinate systems examined here, however, this reciprocal term could be represented in the required separable form.

The two passes are described in detail below.

\subsection{Pass I: SOP propagation through the internal-to-Cartesian transformation}\label{sec:passI}

In the first pass, the Cartesian coordinates are constructed as functions of the internal coordinates by propagating through the internal-to-Cartesian transformation $F_X(\mathbf{q})$ using SOP arithmetic.
The full $M$-dimensional direct-product grid is never formed.
Instead, each internal coordinate is initialized as a single-term SOP object,
\begin{align}\label{eq:q_k}
q_k = 1_1\otimes\cdots\otimes1_{k-1} \otimes q_k \otimes1_{k+1}\otimes\cdots\otimes1_M,
\end{align}
where $1_i$ is the constant unit function on the one-dimensional grid for coordinate $q_i$.

For common coordinate systems, such as Z-matrix definitions, $F_X(\mathbf{q})$ consists largely of sums, products, and trigonometric functions.
Operations with finite separable representations can be propagated directly in SOP form.
For example, if $r_1=q_1$ and $\alpha=q_3$, then
\begin{align}\label{eq:r_cosalpha}
r_1\cos\alpha=r_1(q_1)\otimes1(q_2)\otimes\cos[\alpha(q_3)]
\end{align}
is a single product term.
Here, the factors $r_1(q_1)$ and $\cos[\alpha(q_3)]$ are stored as their values on the corresponding one-dimensional grids.
Similarly an expression involving two coordinates, 
\begin{align}\label{eq:cos_a_plus_b}
\cos(\alpha+\beta)=\cos\alpha\cos\beta-\sin\alpha\sin\beta
\end{align}
has an exact two-term SOP representation.

Propagation of the initial coordinate objects in~\eqref{eq:q_k} through the computational graph of $F_X(\mathbf{q})$ generates an SOP representation for each Cartesian coordinate,
\begin{align}
r_{i\alpha}^{\text{(SOP)}}(q_1,\dots,q_M)=\sum_t f_{t,i\alpha}^{(1)}(q_1) \cdots f_{t,i\alpha}^{(M)}(q_M).
\label{eq:r_sop}
\end{align}
The one-dimensional factors $f_{t,i\alpha}^{(k)}(q_k)$ are generated automatically on the corresponding one-dimensional grids as the user-defined transformation $F_X(\mathbf{q})$ is evaluated.
Only one-dimensional arrays are stored and manipulated and the corresponding functions are never evaluated on the full direct-product grid.

As a simple example, consider a triatomic molecule described by two bond lengths, $r_1$ and $r_2$, and a valence angle $\alpha$.
An internal-to-Cartesian transformation may be defined as
\begin{minted}[breaklines, breakanywhere=true, breakautoindent=true,fontsize=\small, linenos, numbersep=7pt, xleftmargin=0em]{python}
import numpy as np

def internal_to_cartesian(q):
    r1, r2, a = q[0], q[1], q[2]
    return np.array(
        [
            [0.0, 0.0, 0.0],
            [r1*np.sin(a/2), 0.0, r1*np.cos(a/2)],
            [-r2*np.sin(a/2), 0.0, r2*np.cos(a/2)],
        ],
        dtype=object,
    )
\end{minted}
When the corresponding one-dimensional grids for $r_1$, $r_2$, and $\alpha$ are initialized as $q_0$, $q_1$, and $q_2$, respectively, the transformation can be evaluated directly with SOP arithmetic.
For example, the $x$ coordinates are
\begin{align}
r_{1x}^\text{(SOP)}(q_0,q_1,q_2)&=0(q_0)\otimes 0(q_1)\otimes 0(q_2), \\ \nonumber
r_{2x}^\text{(SOP)}(q_0,q_1,q_2)&=q_0\otimes 1(q_1)\otimes\sin(q_2/2), \\ \nonumber
r_{3x}^\text{(SOP)}(q_0,q_1,q_2)&=-1(q_0)\otimes q_1\otimes\sin(q_2/2),
\end{align}
where $1(q_k)$, $-1(q_k)$, and $0(q_k)$ denote constant one-dimensional functions with values 1, $-1$, and 0, respectively.
In this example, we use zero-based indexing for $q_k$ to match the Python implementation above.

Addition and subtraction may increase the number of product terms but preserve the SOP form.
For example, translation to the centre-of-mass frame requires the centre-of-mass coordinate
\begin{align}
    x_\text{COM}^\text{(SOP)} = \frac{1}{m_\text{tot}}\sum_{i} m_i r_{ix}^\text{(SOP)},
\end{align}
where $m_\text{tot}=m_1+m_2+m_3$.
For the coordinate definition above,
\begin{align}
    x_\text{COM}^\text{(SOP)} &= \frac{m_1}{m_\text{tot}} 0(q_0)\otimes 0(q_1)\otimes 0(q_2) \\ \nonumber
    &+ \frac{m_2}{m_\text{tot}}q_0\otimes 1(q_1)\otimes\sin(q_2/2) \\ \nonumber
    &+ \frac{m_3}{m_\text{tot}}[-1(q_0)]\otimes q_1\otimes\sin(q_2/2)
\end{align}
is a three-term SOP.

\subsection{Pass II: geometry-aware reverse-mode differentiation through Cartesian-to-internal transformation}\label{sec:passII}

In the second pass, the Cartesian-to-internal transformation $F_Q(\mathbf{r})$ is traced to construct its computational graph.
Reverse-mode AD is then applied to obtain the derivatives $s^{(\text{vib})}_{\lambda,i\alpha}$ in~\eqref{eq:svib}.
The central idea is to formulate the local derivative rules in forms favorable to an SOP representation.
Mathematically equivalent derivative expressions can differ substantially in their separability.
We therefore use forms that retain known geometric quantities, particularly those that coincide with internal coordinates.

Consider, for example, the bond length $r$ between atoms $A$ and $B$, $r=|\mathbf{r}_B-\mathbf{r}_A|$.
Its computational graph may be written as
\begin{align}
    d_x &= x_A-x_B, & d_y &= y_A-y_B, \\ \nonumber
    d_z &= z_A-z_B, & s &= d_x^2 + d_y^2 + d_z^2, \\ \nonumber
    r &= \sqrt{s}.
\end{align}
Direct reverse-mode differentiation gives
\begin{align}\label{eq:dr_AD}
\partial r/\partial {\mathbf r}_B=|\mathbf{r}_B-\mathbf{r}_A|/\sqrt{d_x^2+d_y^2+d_z^2}.
\end{align}
Although this expression is simple to evaluate numerically, it is inconvenient for subsequent SOP evaluation.
Its denominator is the square root of a sum of multidimensional SOP objects and need not have finite separable representation.
The denominator, however, is already known, $\sqrt{d_x^2+d_y^2+d_z^2}=r$.
We therefore use
\begin{align}\label{eq:dr_geom}
\partial r/\partial {\mathbf r}_B=|\mathbf{r}_B-\mathbf{r}_A|/r.
\end{align}
If $r$ is an internal coordinate, $1/r$ is simply a one-dimensional function on its grid.
\eqref{eq:dr_geom} is therefore directly compatible with the SOP representation, unlike the algebraically equivalent form in~\eqref{eq:dr_AD}.

The same principle applies to angular coordinates.
Consider the bond angle $\alpha$ formed by atoms $A$, $B$, and $C$.
Its evaluation may be written as
\begin{align}
    \mathbf{u} &= \mathbf{r}_A - \mathbf{r}_B, & \mathbf{v} &= \mathbf{r}_C - \mathbf{r}_B, \\ \nonumber
    a &= |\mathbf{u}|, & b &= |\mathbf{v}|, \\ \nonumber
    c &= \frac{\mathbf{u}\cdot\mathbf{v}}{ab}, & \alpha &= \arccos c.
\end{align}
Generic reverse-mode differentiation of the final operation gives $d\alpha=-1/\sqrt{1-c^2} dc$.
Expanding $\sqrt{1-c^2}$ in terms of the underlying Cartesian quantities may produce a complicated multidimensional expression.
However, since $\sqrt{1-c^2}=\sin\alpha$, the local derivative rule becomes $d\alpha = -dc/\sin\alpha$.
If $\alpha$ is an internal coordinate, $1/\sin\alpha$ is again a one-dimensional function on its grid.
The remaining derivatives entering $dc$ contain analogous factors $1/a$ and $1/b$, which can likewise be retained as one-dimensional functions when $a$ and $b$ correspond to internal coordinates.

These examples define the basic principle of geometry-aware reverse-mode AD: whenever an intermediate expression can be identified with a known geometric quantity, it is retained in that form rather than expanded into its Cartesian definition.
Bond lengths, angles, and dihedral angles can thus enter the derivative expressions directly as one-dimensional functions, preserving separability and avoiding unnecessary growth of the SOP representation.

The method is implemented through specialized reverse-differentiation rules and a set of geometric primitives for bond lengths, angles, and dihedral angles.
For example, the following Cartesian-to-internal transformation defines valence coordinates for formaldehyde (H$_2$CO):
\begin{minted}[breaklines, breakanywhere=true, breakautoindent=true,fontsize=\small, linenos, numbersep=7pt, xleftmargin=0em]{python}
import numpy as np
from keosop.revad import dihedral, dot, norm

def cartesian_to_internal(xyz):
    C, O, H1, H2 = xyz

    CO = O - C
    CH1 = H1 - C
    CH2 = H2 - C

    rCO = norm(CO)
    rCH1 = norm(CH1)
    rCH2 = norm(CH2)

    aOCH1 = np.arccos(dot(CO,CH1)/(rCO*rCH1))
    aOCH2 = np.arccos(dot(CO,CH2)/(rCO*rCH2))

    tau = dihedral(H1, C, O, H2)
    dtau = tau + np.pi

    return np.array(
        [rCO, rCH1, rCH2, aOCH1, aOCH2, dtau],
        dtype=object,
    )
\end{minted}
Here, \texttt{dihedral} is a geometric primitive recognized by the tracing and reverse-differentiation procedure.
It evaluates the signed dihedral angle and provides a specialized reverse rule, avoiding expansion of its derivative into a long sequence of elementary Cartesian operations.
After reverse differentiation, the remaining Cartesian quantities are replaced by their SOP representations obtained in Pass~I.

The complete vibrational $G$-matrix calculation requires the two coordinate transformations in~\eqref{eq:fx_fq}, the atomic masses, and a one-dimensional grid for each internal coordinate.
For H$_2$CO, for example,
\begin{minted}[breaklines, breakanywhere=true, breakautoindent=true,fontsize=\small, linenos, numbersep=7pt, xleftmargin=0em]{python}
import numpy as np
from keosop.gmat import Gmat

rad = np.pi / 180

# One-dimensional grid for each coordinate
grids = [
    np.linspace(0.8, 3.0, 1000),  # r_{CO}
    np.linspace(0.8, 3.0, 1000),  # r_{CH1}
    np.linspace(0.8, 3.0, 1000),  # r_{CH2}
    np.linspace(30*rad, 170*rad, 1000),  # a_{H1CO}
    np.linspace(30*rad, 170*rad, 1000),  # a_{H2CO}
    np.linspace(-60*rad, 60*rad, 1000),  # dtau
]

# Initialize the SOP G-matrix representation
gmat = Gmat(grids, masses, internal_to_cartesian, cartesian_to_internal)

# Construct vibrational G-matrix
g_vib_sop = gmat.run()
\end{minted}

Each \texttt{g\_vib\_sop[$\lambda$,$\mu$]} represents one matrix element $G_{\lambda\mu}$ in the form of~\eqref{eq:gmat_SOP}.
Its \texttt{terms} attribute contains the $N_t$ product terms, each composed of $M$ one-dimensional factors $g_{t,\lambda\mu}^{(k)}(q_k)$.
If all coordinate grids contain $N_p$ points, each term may be viewed as an array of shape $(M,N_p)$.
At no stage is the corresponding $N_p^M$ direct-product grid constructed.

\subsection{Term compression}\label{sec:compression}

Propagation of SOP objects through the arithmetic operations defining $F_X(\mathbf q)$, and the subsequent construction of the $G$-matrix, can rapidly increase the number of product terms.
Regular compression is therefore required to keep the intermediate expressions compact.
The basic compression step combines product terms that differ only in one coordinate factor.
For example,
\begin{align}\label{eq:two_term_compress}
&f_t^{(1)}(q_1)\cdots f_t^{(k)}(q_k)\cdots f_t^{(M)}(q_M) \\ \nonumber
&+f_t^{(1)}(q_1)\cdots g_t^{(k)}(q_k)\cdots f_t^{(M)}(q_M) \\ \nonumber
&=f_t^{(1)}(q_1)\cdots \underbrace{\left[f_t^{(k)}(q_k)+g_t^{(k)}(q_k)\right]}_{h_t^{(k)}(q_k)} \cdots f_t^{(M)}(q_M).
\end{align}
Thus, two product terms can be replaced by one whenever their factors are identical in all but one coordinate.
Applying this operation successively over the $M$ coordinates can substantially reduce the number of SOP terms without changing the represented function.

We used two complementary compression schemes.
The first identifies identical one-dimensional factors by exact hashing of their grid values.
Terms with identical factors in all but one coordinate are grouped by their hash values and combined according to~\eqref{eq:two_term_compress}.
Hashing avoids an explicit comparison of all pairs of terms and provides an efficient exact compression.

The second scheme allows one-dimensional factors to be matched within a prescribed numerical tolerance.
This captures additional equivalence that may be obscured by small floating-point differences.
It is more expensive, however, because pairwise similarity tests scale as $\mathcal{O}(N_t^2)$ for $N_t$ product terms.
We therefore apply exact hash-based compression first and tolerance-based compression only to the reduced expression.

Compression is invoked automatically during SOP arithmetic.
After additions and multiplications, terms are combined when possible.
During construction of the $G$-matrix from~\eqref{eq:gmat}, more extensive compression is triggered when the number of terms exceeds a prescribed threshold, typically $N_t=10-100$.
This limits the growth of intermediate expressions while avoiding the cost of repeatedly compressing small SOP expressions.

\subsection{Truncated \emph{N}-mode representation}\label{sec:nmode}

An exact SOP representation is not always the most convenient form for variational calculations.
Although each term is separable, a single product may contain non-constant factors for many coordinates and therefore couple many vibrational nodes.
Evaluation of the resulting matrix elements can become costly for large basis sets.
A truncated \emph{N}-mode representation limits each product term to at most $N$ explicitly coupled coordinates.
In practice, accurate approximations can often be obtained with small $N$~\cite{Schneider_JCP160_2024}.

The SOP representation provides a direct route to such an expansion.
Consider a single product term
\begin{align}
P_t(\mathbf q)=\prod_{k=1}^{M} g_t^{(k)}(q_k),
\end{align}
where the $G$-matrix indices $\lambda$ and $\mu$ have been omitted for clarity.
For a reference geometry $\mathbf q^{(0)}$, define $g_t^{(k,0)}=g_t^{(k)}(q_k^{(0)})$ and $\Delta g_t^{(k)}(q_k)=g_t^{(k)}(q_k)-g_t^{(k,0)}$.
Each factor can then be written as $g_t^{(k)}(q_k)=g_t^{(k,0)}+\Delta g_t^{(k)}(q_k)$, so that
\begin{align}
P_t(\mathbf q) = \prod_{k=1}^{M} \left[g_t^{(k,0)}+\Delta g_t^{(k)}(q_k)\right].
\end{align}

Expanding the product gives
\begin{align}
P_t(\mathbf q) &= \prod_k g_t^{(k,0)} + \sum_i \Delta g_t^{(i)}(q_i) \prod_{k\neq i}g_t^{(k,0)} \\ \nonumber
&+ \sum_{i<j} \Delta g_t^{(i)}(q_i) \Delta g_t^{(j)}(q_j) \prod_{k\neq i,j}g_t^{(k,0)} +\cdots .
\end{align}
These terms constitute to the zero-mode, one-mode, two-mode, and higher-mode contributions, respectively.
Truncation after order $N$ retains only products containing at most $N$ deviation factors $\Delta g_t^{(k)}$.
Each retained term therefore depends explicitly on no more than $N$ internal coordinates.

The expansion is applied independently to each term of the original SOP representation and requires only the one-dimensional factors $g_t^{(k)}(q_k)$ and their values at the reference geometry.
The full $M$-dimensional function is therefore never constructed.

The $N$-mode expansion is not an SOP compression.
Rather it trades dimensionality of individual product terms for their number.
A single $m$-mode product generates, before compression, $\sum_{n=0}^{N}\binom{m}{n}$ terms in an \emph{N}-mode expansion.
The number of terms may therefore increase substantially, but each term involves at most $N$ non-constant one-dimensional factors.
This reduced mode coupling can simplify the evaluation of matrix elements in variational calculations.
Moreover, terms generated from different original SOP products may coincide and can subsequently be combined using the compression procedures described in~\autoref{sec:compression}.

\subsection{Frame conditions and rotational KEO}\label{sec:rotations}

The rotational and rovibrational parts of the KEO require derivatives of the rotational coordinates $\theta_\alpha$, $\alpha=x,y,z$, with respect to the Cartesian coordinates,
\begin{align}
s^{(\text{rot})}_{\alpha,i\beta}=\frac{\partial\theta_\alpha}{\partial r_{i\beta}}.
\end{align}
These derivatives enter the rotational and rovibrational $G$-matrices in the same manner as the internal-coordinate derivatives in~\eqref{eq:svib} enter the vibrational $G$-matrix in~\eqref{eq:gmat}.
We obtain them following the approach of Sørensen~\cite{Sorensen_1979}, reducing the problem to the three-dimensional rotational subspace and requiring the inversion of only a $3\times3$ matrix.

The orientation of the body-fixed frame is specified by three conditions
\begin{align}
C_\alpha(\mathbf{r})=0, \quad \alpha=1,2,3 .
\end{align}
For example, the conditions may place an atom to a coordinate plane, align a bond with a body-fixed axis, or define an Eckart frame.
For an arbitrary infinitesimal Cartesian displacement, their variation is
\begin{align}\label{eq:dC}
\delta C_\alpha = \sum_{i\beta} c_{\alpha,i\beta}\delta r_{i\beta},\quad c_{\alpha,i\beta}=\frac{\partial C_\alpha}{\partial r_{i\beta}}.
\end{align}
An infinitesimal rotation $\delta\boldsymbol{\theta}=(\delta\theta_x, \delta\theta_y, \delta\theta_z)$ produces the Cartesian displacement
\begin{align}\label{eq:dr}
\delta r_{i\alpha} = \sum_{\beta=x,y,z} t_{i\alpha,\beta} \delta\theta_\beta,
\end{align}
with
\begin{align}\label{eq:trot}
t_{i\alpha,\beta} = \left(\mathbf{e}_\beta \times \mathbf{r}_{i}\right)_\alpha.
\end{align}
Substitution of~\eqref{eq:dr} into~\eqref{eq:dC} gives
\begin{align}
\delta C_\alpha = \sum_\beta J_{\alpha\beta}\delta\theta_\beta, \qquad
J_{\alpha\beta} = \sum_{i\gamma} c_{\alpha,i\gamma}t_{i\gamma,\beta}.
\end{align}
Thus, $J_{\alpha\beta}$ describes the response of frame condition $C_\alpha$ to an infinitesimal rotation about body-fixed axis $\beta$.
In matrix notation,
\begin{align}
\delta\boldsymbol{\theta} = \mathbf{J}^{-1}\delta\mathbf{C} = \mathbf{J}^{-1}\mathbf{c}\delta\mathbf{r},
\end{align}
provided that $\mathbf{J}$ is non-singular.
The required rotational derivatives follow directly
\begin{align}\label{eq:srot}
s^{(\text{rot})}_{\alpha,i\beta} = \sum_{\gamma=x,y,z} [J^{-1}]_{\alpha\gamma} c_{\gamma,i\beta}.
\end{align}
All quantities in~\eqref{eq:dC}--\eqref{eq:srot} are constructed using SOP algebra.
The Cartesian coordinates are generated in SOP representation in Pass~I (see \autoref{sec:passI}).
The frame conditions must therefore satisfy 
\begin{align}\label{eq:c=0}
C_\alpha[F_X(\mathbf{q})] = 0
\end{align}
for all internal geometries represented by $F_X$.
They must also be independent, with $\det\mathbf{J}\neq 0$, so that all three rotational degrees of freedom are fixed.
An exact SOP construction further requires the reciprocal quantities entering $\mathbf{J}^{-1}$ to possess finite separable representations.

The frame conditions $C_\alpha$ may be specified explicitly by the user, but the present implementation can also infer them from $F_X(\mathbf{q})$.
We search for identities that are at most quadratic in the Cartesian coordinates,
\begin{align}\label{eq:C_quadratic}
C(\mathbf{R}) = a_0 + \sum_i a_i R_i + \sum_{i\leq j} a_{ij}R_i R_j = 0,
\end{align}
where
\begin{align}
\mathbf{R}=(R_1,R_2,\ldots,R_{3N}) = (x_1,y_1,z_1,\ldots,z_N),
\end{align}
and each $R_i$ is itself an SOP function of the internal coordinates.
Candidate identities are obtained from the numerical null space of the Gram matrix
\begin{align}\label{eq:kpq}
K_{pq} = \langle M_p,M_q\rangle,
\end{align}
constructed from the monomials
\begin{align}
M_p\in\{1,R_1,\ldots,R_{3N}, R_1^2,R_1R_2,\ldots,R_{3N}^2\}.
\end{align}
Because each monomial $M_p$ has an SOP representation, the inner products in~\eqref{eq:kpq} reduce to products of one-dimensional contractions and the multidimensional direct-product grid is never constructed.
Before computing the null space, the monomials are normalized by their Gram-matrix norms to improve numerical conditioning.

The resulting null-space vectors define candidate frame conditions.
Each candidate is subsequently verified with SOP arithmetic, and only identities satisfying~\eqref{eq:c=0} are retained.
Triples of conditions are then tested for $\det\mathbf{J}\neq 0$ to ensure that they fix all three rotational degrees of freedom.

The present implementation selects the first valid set of three independent frame conditions.
This criterion is sufficient to define a body-fixed frame, but not necessarily to select the most useful one.
A suitable frame should also yield a finite and preferably compact SOP representation of $\mathbf{J}^{-1}$ and respect the molecular symmetry.
For symmetric molecules, in particular, the embedding should permit the rotational basis functions to be classified according to the irreducible representations of the molecular symmetry group~\cite{Mellor_MolPhys120_2022}.
Automatic frame selection based on separability and symmetry is a subject of future development.

When suitable frame conditions can be inferred automatically, no additional user input is required to construct the rotational and rovibrational $G$-matrices.
These contributions are requested through \texttt{Gmat.run()}:
\begin{minted}[breaklines, breakanywhere=true, breakautoindent=true,fontsize=\small, linenos, numbersep=7pt, xleftmargin=0em]{python}
# Initialize the SOP G-matrix representation
gmat = Gmat(grids, masses, internal_to_cartesian, cartesian_to_internal)

# Construct vibrational, rovibrational, and rotational blocks
g_vib_sop, g_rovib_sop, g_rot_sop = gmat.run(return_rot=True)
\end{minted}

\subsection{Pseudopotential}\label{sec:pseudo}

Evaluation of the pseudopotential requires first and second derivatives of the vibrational and rotational $s$-vectors in~\eqref{eq:svib} and \eqref{eq:srot} with respect to the internal coordinates (see, e.g., Appendix~2 of~\refcite{Mellor_MolPhys120_2022}):
\begin{align}
U &=\frac{1}{8}\sum_{i=1}^{N}\frac{1}{m_i} \sum_{\beta,\beta'=x,y,z}
\left( {\mathbf e}_{\beta}\times \mathbf s_{\beta,i}^{(\mathrm{rot})} \right) \cdot
\left( {\mathbf e}_{\beta'} \times \mathbf s_{\beta',i}^{(\mathrm{rot})} \right) \\ \nonumber
&+\frac{1}{4}\sum_{i=1}^{N}\frac{1}{m_i}\sum_{\lambda=1}^{M}\sum_{\beta=x,y,z}
\left( \hat{\mathbf e}_{\beta} \times \mathbf s_{\lambda,i}^{(\mathrm{vib})} \right) \cdot
\frac{\partial \mathbf s_{\beta,i}^{(\mathrm{rot})}}{\partial q_{\lambda}} \\ \nonumber
&-\frac{1}{4}\sum_{i=1}^{N}\frac{1}{m_i} \sum_{\lambda,\mu=1}^{M}
\mathbf s_{\lambda,i}^{(\mathrm{vib})} \cdot
\frac{\partial^2 \mathbf s_{\mu,i}^{(\mathrm{vib})}}{\partial q_{\lambda}\,\partial q_{\mu}}
\\ \nonumber
&-\frac{1}{8}\sum_{i=1}^{N}\frac{1}{m_i} \sum_{\lambda,\mu=1}^{M}
\frac{\partial \mathbf s_{\lambda,i}^{(\mathrm{vib})}}{\partial q_{\lambda}} \cdot
\frac{\partial \mathbf s_{\mu,i}^{(\mathrm{vib})}}{\partial q_{\mu}}.
\end{align}
Direct evaluation would therefore involve derivatives of the internal and rotational coordinates (or equivalently, of the frame conditions) with respect to the Cartesian coordinates up to third order.
The present reverse-mode AD provides only first derivatives.
Although higher derivatives could in principle be obtained by nested differentiation, extending this procedure to the frame conditions of~\autoref{sec:rotations} would be considerably more involved.

We instead exploit the SOP representation already available for the vibrational and rotational $s$-vectors.
A component of either type can be written as
\begin{align}
s(q_1,\ldots,q_M) = \sum_t^{N_t}g_t^{(1)}(q_1)\cdots g_t^{(M)}(q_M).
\end{align}
Its derivatives with respect to the internal coordinate follow directly from the product rule
\begin{align}
\frac{\partial s}{\partial q_\lambda} = \sum_t^{N_t}g_t^{(1)}(q_1)\cdots \frac{dg_t^{(\lambda)}(q_\lambda)}{dq_\lambda}\cdots g_t^{(M)}(q_M),
\end{align}
with analogous expressions for second and mixed derivatives.
Multidimensional differentiation is thus reduced to derivatives of the one-dimensional factors $g_t^{(k)}(q_k)$.

The one-dimensional derivatives are evaluated numerically by finite-differences.
For each user-supplied grid point, the coordinate grid is temporarily augmented with the stencil points required by the finite-difference formula.
By default, the implementation uses a five-point stencil with a step size of 0.001 for each coordinate.
Both settings can be adjusted through the corresponding function arguments.
The vibrational and rotational $s$-vectors are evaluated in SOP form on these augmented one-dimensional grids, from which the required first and second derivatives of the factors are obtained.

The multidimensional derivatives entering the pseudopotential are then assembled algebraically from these one-dimensional derivatives using the product rule.
Thus, no multidimensional finite-difference grid is required, numerical differentiation is performed only along individual coordinates, while all coupling between coordinates is retained through the SOP representation.

The present framework can, in principle, also be used to evaluate the Euclidean volume element, proportional to $\left(\det \mathbf{G}\right)^{-1/2}$.
Its automatic construction in SOP form is not guaranteed, however, because taking the inverse square root of the determinant may require additional analytical identities or numerical approximation beyond the currently implemented rules (see \autoref{sec:limitations}).

\subsection{Tracing of potential energy and property surfaces}

The same SOP machinery can be used to construct separable representations of PESs, dipole moment surfaces, and other coordinate-dependent properties.
If a surface is defined in the internal coordinates, or intermediate functions that possess finite separable representations, SOP objects can be propagated directly through its computational graph.

This is useful for converting externally generated surfaces, such as polynomial or fitted representations in internal coordinates, into a form suitable for efficient evaluation of matrix elements.
Depending on the form of the original surface, a separable representation may be obtained by direct SOP propagation or by more general approaches such as Taylor-mode AD expansions~\cite{Yachmenev_JCP163_2025} or multidimensional fitting~\cite{Schroeder_JCP_152_2020, Schroeder_JCP147_2017, Ziegler_JCP144_2016, Sadri_JCP141_2014}.

The separable structure of a surface may be obscured by its computational implementation.
Tracing the computational graph with SOP objects can expose this structure when the constituent operations and simplification rules admit finite SOP representations.
The resulting surface can then be used directly in variational calculations or converted to the truncated \emph{N}-mode form described in~\autoref{sec:nmode}.

SOP tracing also provides a diagnostic of the functional form of a surface: it determines whether a supplied representation remains closed within the implemented SOP algebra and can therefore be reduced to an exact finite SOP representation without multidimensional fitting or AD expansion.

\subsection{When a finite SOP representation is not available}\label{sec:limitations}

For some coordinate systems, intermediate quantities required to construct the KEO may not possess a finite SOP representation.
Alternatively, such a representation may exist but remain inaccessible to the implemented transformation and simplification rules.
Examples include factors arising in the derivatives $\partial q_\lambda/\partial r_{i\alpha}$ (\autoref{sec:passII}) or the inversion of the rotational-frame matrix $\mathbf{J}$ (\autoref{sec:rotations}).
Therefore, when the construction procedure fails, it does not by itself mean that no finite SOP representation exists.

Before introducing numerical approximation, the available exact SOP transformations and simplification rules should be applied.
Sums, products, and nonnegative integer powers of SOP expressions are evaluated directly using distributive multiplication.
Simplification combines terms with common factors, removes vanishing contributions, and identifies constant one-dimensional factors within the specified numerical tolerances.
This can expose cancellations and identities such as $\sin^2q+\cos^2q=1$.
Reciprocals are evaluated directly when the denominator reduces to a single separable product or depends on only one coordinate.

The standard SOP implementation also applies sine and cosine addition formulas,
\begin{align}
\cos(x+y) &= \cos{x}\cos{y}-\sin{x}\sin{y}, \\  \nonumber
\sin(x+y)&=\sin{x}\cos{y}+\cos{x}\sin{y},
\end{align}
recursively to arguments of the form $\sum_k f_k(q_k)+\text{const}$, where each $f_k(q_k)$ depends on a single coordinate.
These identities provide exact finite SOP representations for functions that initially appear to couple several coordinates.

Additional geometric identities are incorporated into the derivative construction.
Bond lengths and angles that coincide with defined internal coordinates are reused as one-dimensional coordinate factors (\autoref{sec:passII}).
In dihedral derivatives, identities such as
\begin{align}
||\mathbf{u}\times \mathbf{v}||^2 = ||\mathbf{u}||^2||\mathbf{v}||^2\sin^2\theta,
\end{align}
are used to factor geometric denominators.
These rules avoid unnecessary numerical approximation but do not guarantee recognition of every mathematically separable expression.

If an operation remains outside the supported SOP algebra, the present implementation raises an error.
A possible extension would introduce a finite-rank approximation locally at that stage, for example, by a canonical polyadic decomposition~\cite{Schroeder_JCP_152_2020} or Kronecker-product fitting~\cite{Ziegler_JCP144_2016}.
Propagation through the remainder of the computational graph could then proceed using standard SOP operations.

A more general implementation combining the existing rules with more general symbolic simplification and local low-rank fitting would broaden the range of coordinate transformations and property surfaces that can be treated, while retaining exact SOP propagation whenever possible.
Automatic fitting of unsupported intermediate functions remains to be implemented and tested.

\subsection{Tracing singular terms}\label{sec:singular}

For molecular vibrations that approach coordinate singularities it can be useful to retain known singular factors analytically rather than evaluate them on numerical grids.
We therefore provide an optional experimental extension of the standard SOP representation in which each product term may carry a protected analytical prefactor.
This extension is implemented in \texttt{keosop.sing.gmat} module.
Typical examples include $q_k^{-1}$, $q_k^{-2}$, $\sin^{-2}q_k$~\cite{Yurchenko_JCP153_2020, Chubb_JCP149_2018}.
These factors are propagated analytically, while the remaining regular factors are represented numerically on their one-dimensional grids.

With this extension, the $G$-matrix representation in~\eqref{eq:gmat_SOP} becomes
\begin{align}
G_{\lambda\mu}(\mathbf{q})=\sum_{t}^{N_t}S_t(\mathbf{q})\left[\tilde{g}_{t,\lambda\mu}^{(1)}(q_1) \cdots \tilde{g}_{t,\lambda\mu}^{(M)}(q_M)\right],
\end{align}
where $\mathbf{q}=(q_1,\ldots,q_M)$, $S_t(\mathbf{q})$ is the protected analytical prefactor and $\tilde{g}_{t,\lambda\mu}^{(k)}(q_k)$ are the regular numerical factors.

The protected prefactor is stored as metadata associated with each SOP term rather than as an additional numerical grid factor. For example,
\begin{align}\nonumber
q_0^{-2}\sin^{-2}{q_2}
\end{align}
may be represented internally by the signature
\begin{center}
\mintinline{python}{((0, "q", -2.0), (2, "sin", -2.0))}
\end{center}
where each tuple specifies the coordinate index, functional form, and exponent.
The singular dependence is therefore retained explicitly without evaluating it on a grid that may contain the corresponding singular point.

Protected factors belong to individual SOP terms rather than to an entire $G$-matrix element.
For example, consider a matrix element in Jacobi coordinates of the form
\begin{align}
G_{\theta\theta}=R^{-2}A(\mathbf q)+r^{-2}B(\mathbf q)
\end{align}
Terms contributing to the first part carry the signature
\begin{center}
\mintinline{python}{((0, "q", -2),)}
\end{center}
while those contributing to the second carry
\begin{center}
\mintinline{python}{((1, "q", -2),)}
\end{center}
assuming $R=q_0$ and $r=q_1$.
The distinct singular structures of the two contributions are thus preserved within the same $G$-matrix element.

The protected signatures participate directly in SOP arithmetic.
Under addition, terms can be combined only when their protected signatures are identical.
For example, if
\begin{align}\nonumber
A&=R^{-2}f_1(R,r)+r^{-2}f_2(R,r), \\ \nonumber
B&=R^{-2}g_1(R,r),
\end{align}
then
\begin{align}\nonumber
A+B&=R^{-2}\left[f_1(R,r)+g_1(R,r)\right]+r^{-2}f_2(R,r).
\end{align}
The protected signature therefore forms part of the identity of an SOP term during the compression procedure described in~\autoref{sec:compression}.

Under multiplication, protected factors are combined analytically, while the regular factors are multiplied using the standard SOP algebra.
For example,
\begin{align}\nonumber
\left[R^{-1}f_1(R,r)\right]&\left[R^{-1}\sin^{-1}{(\theta)}g_1(R,r)\right]=\\ \nonumber
&R^{-2}\sin^{-1}{(\theta)} f_1(R,r)g_1(R,r)
\end{align}
At the metadata level, this corresponds to
\begin{center}
\mintinline{python}{((0, "q", -1),)}
\end{center}
multiplied by
\begin{center}
\mintinline{python}{((0, "q", -1), (2, "sin", -1))}
\end{center}
to give
\begin{center}
\mintinline{python}{((0, "q", -2), (2, "sin", -1))}
\end{center}
assuming $R=q_0$ and $\theta=q_2$.
The regular factors $f_1$ and $g_1$ are multiplied independently as ordinary numerical SOP factors.
Known singular coordinate dependence thus remains explicit and analytical throughout the calculation.

Singularity tracing can examine multiple coordinates simultaneously, including the full coordinate set.
In practice, we recommend specifying the relevant coordinate indices and expected functional forms, since unrestricted tracing may introduce unnecessary protected factors and complicate SOP simplification.
For acetylene (HCCH), the H$_1$--C--C--H$_2$ dihedral angle becomes undefined when either H--C--C valence angle reaches $180^\circ$.
If both angles reach $180^\circ$, the molecule is linear, and its orientation about the body-fixed $z$ axis, aligned with the C--C bond, is also undefined.
For these angular singularities, factors of the form $1/\sin\theta$, where $\theta$ is the corresponding valence angle, are treated as protected singular factors.
If the two valence angles have coordinate indices 3 and 4, the following input traces the associated angular singularities in the $G$-matrix and pseudopotential:
\begin{minted}[breaklines, breakanywhere=true, breakautoindent=true,fontsize=\small, linenos, numbersep=7pt, xleftmargin=0em]{python}
from keosop.sing.gmat import Gmat
...
gmat = Gmat(
    grids,
    masses,
    internal_to_cartesian,
    cartesian_to_internal,
    trace_singularities=True,
    singularity_coo=(3, 4),
    singularity_kinds=("sin",),
)

gvib_sop, grovib_sop, grot_sop = gmat.run(return_rot=True)
pseudo_sop = gmat.build_pseudopotential_fdf()
\end{minted}

The present implementation has an important limitation.
Although it recognizes common coordinate singularities, it may also retain protected denominator factors that are explicitly canceled by factors contained in the numerical part of the same term or by cancellations among different SOP terms.
The resulting representation remains numerically correct, but its protected signature may suggest a singularity that is absent from the complete expression.
Such artificial singular factors obscure the analytical structure of the KEO and complicate comparison with closed-form expressions.
More complete detection and elimination of these cancellations remains a subject for further development.

\section{Examples}

\begin{table*}[t]
    \centering
    \caption{\label{tab:timings}
        Construction times, sampled peak resident memory usage, and maximum term counts for the total $G$-matrix ($G^\text{(tot)}$) and pseudopotential ($U$) for different molecules and coordinate representations.
        Calculations were performed on a single CPU core of an Apple M4 Pro using Python~3.12 and NumPy~2.3.5.
        Memory values are reported for $N_{\mathrm{grid}}=1000$ and represent the peak process resident-set size (RSS) observed during each construction stage.
        Term counts are the maximum over the elements of each $G$-matrix block and the number of terms in $U$. Here, $M$ is the number of internal coordinates, and $N_{\mathrm{grid}}$ is the number of points per one-dimensional grid.
    }
    \setlength{\tabcolsep}{3pt}
    \renewcommand{\arraystretch}{1.1}
    \begin{tabular*}{\linewidth}{
        @{\extracolsep{\fill}}
        l c
        *{6}{S[table-format=2.2]}
        S[table-format=5.0]
        S[table-format=5.0]
        S[table-format=2.0]
        S[table-format=1.0]
        S[table-format=1.0]
        S[table-format=3.0]
        @{}
    }
        \toprule
        System & $M$
        & \multicolumn{6}{c}{Construction time (s)}
        & \multicolumn{2}{c}{Peak RSS (MiB)}
        & \multicolumn{4}{c}{Maximum term counts} \\
        \cmidrule(lr){3-8}
        \cmidrule(lr){9-10}
        \cmidrule(l){11-14}
        & &
        \multicolumn{2}{c}{$N_{\mathrm{grid}}=10$}
        & \multicolumn{2}{c}{$N_{\mathrm{grid}}=100$}
        & \multicolumn{2}{c}{$N_{\mathrm{grid}}=1000$}
        & \multicolumn{2}{c}{$N_{\mathrm{grid}}=1000$}
        & \multicolumn{4}{c}{} \\
        \cmidrule(lr){3-4}
        \cmidrule(lr){5-6}
        \cmidrule(lr){7-8}
        \cmidrule(lr){9-10}
        & &
        {$G^{(\mathrm{tot})}$} & {$U$}
        & {$G^{(\mathrm{tot})}$} & {$U$}
        & {$G^{(\mathrm{tot})}$} & {$U$}
        & {$G^{(\mathrm{tot})}$} & {$U$}
        & {$G^{(\mathrm{vib})}$}
        & {$G^{(\mathrm{rovib})}$}
        & {$G^{(\mathrm{rot})}$}
        & {$U$} \\
        \midrule
        \multicolumn{12}{@{}l}{\textit{Z-matrix coordinates}} \\
        \addlinespace[2pt]
        Water ($\mathrm{H_2O}$)
        & 3  & 0.03 & 0.04 & 0.04 & 0.06 & 0.06 & 0.37
        & 166 & 232
        & 6  & 2 & 3 & 13 \\
        Formaldehyde ($\mathrm{H_2CO}$)
        & 6  & 0.4  & 0.3  & 0.4  & 0.4  & 0.8  & 1.7
        & 585 & 1785
        & 10 & 7 & 3 & 44 \\
        Formic acid ($\mathrm{HCOOH}$)
        & 9  & 1.7  & 1.2  & 2.0  & 1.6  & 4.2  & 5.3
        & 1220 & 4494
        & 14 & 7 & 3 & 89 \\
        Methanol ($\mathrm{CH_3OH}$)
        & 12 & 3.3  & 2.5  & 3.7  & 3.5  & 7.6  & 11.5
        & 1284 & 6277
        & 19 & 7 & 3 & 145 \\
        Methylamine ($\mathrm{CH_3NH_2}$)
        & 15 & 6.5  & 5.4  & 7.8  & 7.5  & 16.4 & 27.0
        & 1672 & 7490
        & 19 & 7 & 3 & 216 \\
        Ethane ($\mathrm{C_2H_6}$)
        & 18 & 12.7 & 10.8 & 14.9 & 14.9 & 31.8 & 52.2
        & 2123 & 9775
        & 19 & 7 & 3 & 302 \\
        \addlinespace
        \multicolumn{12}{@{}l}{\textit{User-defined coordinates}} \\
        \addlinespace[2pt]
        Water ($\mathrm{H_2O}$)
        & 3 & 0.8 & 0.8 & 0.9 & 1.0 & 1.4 & 3.1
        & 278 & 531
        & 12 & 11 & 4 & 36 \\
        Formaldehyde ($\mathrm{H_2CO}$)
        & 6 & 64.6 & 67.6 & 71.2 & 94.7 & 120.1 & 310.6
        & 1149 & 1983
        & 14 & 6 & 14 & 104  \\
        Fluoromethane ($\mathrm{CH_3F}$)
        & 9 & 5.9 & 47.1 & 6.7 & 47.7 & 11.6 &  52.6
        & 883 & 2347
        & 65 & 35 & 3 & 362 \\
        \bottomrule
    \end{tabular*}
\end{table*}

The public \texttt{keosop} repository at \url{https://github.com/robochimps/keosop} provides Python scripts and interactive Jupyter notebooks that illustrate the method and validate the SOP $G$-matrices and pseudopotentials against direct numerical calculations on multidimensional grids.
The examples cover molecules with three to eight atoms, using both user-defined and automatically generated Z-matrix coordinates.

For all systems tested, deviations in the $G$-matrix elements are of the order $10^{-12}$~$\mathrm{cm^{-1}}$ or smaller.
Pseudopotential deviations are larger, of order $10^{-6}$~$\mathrm{cm^{-1}}$, owing to the one-dimensional finite-difference evaluation of derivatives described in~\autoref{sec:pseudo}.

\autoref{tab:timings} reports construction times and maximum SOP term counts for the $G$-matrix and pseudopotential $U$, using Z-matrix and user-defined coordinates with $N_\text{grid}=10$, 100, and 1000 points per one-dimensional coordinate grid.
Sampled peak resident memory usage is also reported for $N_\text{grid}=1000$.
The Python scripts in the \texttt{examples} folder provide the grid definitions, Z-matrix connection tables or user-defined coordinate functions, and numerical accuracy tests for all listed molecules.

For water, the user-defined coordinates are two bond stretches and one valence angle, with the $z$-axis oriented along the angle bisector.
For formaldehyde, they are three bond stretches, two valence angles, and the deviation of the book dihedral angle from planarity.
The $z$-axis is aligned with the C--O bond, and the $x$-axis lies along the bisector of the book dihedral angle.
For fluoromethane CH$_3$F, they are four bond stretches, three FCH valence angles, and two symmetry-adapted dihedral combinations, $s_1=(2\tau_1-\tau_2-\tau_3)/\sqrt{6}$, $s_2=(\tau_2-\tau_3)/\sqrt{2}$, where $\tau_1 = \mathrm{H_2CFH_3}$, $\tau_2=\mathrm{H_3CFH_1}$, $\tau_3=\mathrm{H_1CFH_2}$.

Construction times increase only moderately as $N_\text{grid}$ increases from 10 to 1000, in contrast to polynomial fitting schemes that require full direct-product grids.
Construction also remains efficient for the Z-matrix examples with 3--18 internal coordinates.
Over this set of molecules, peak resident memory usage increases approximately linearly with the number of internal coordinates, from 166 to 2123 MiB during $G$-matrix construction and from 232 to 9775 MiB during pseudopotential construction (with the $G$-matrix retained in memory).
Pseudopotential construction therefore determines the overall peak memory requirement, reaching approximately 9.5~GiB for ethane.

Both construction times and memory requirements are, however, sensitive to the coordinate representation and molecular frame, as illustrated by the differences between the Z-matrix and user-defined results.
These choices determine the complexity of intermediate SOP expressions and hence the cost of algebraic operations and compression, as well as the memory required to store the intermediate quantities.
Automatic identification of frame constraints may add further overhead.
Thus, even for the same molecule, comparable final SOP sizes need not imply comparable construction effort or peak memory requirements, either in numerical construction or in symbolic derivation.

The final term counts also depend on numerical accuracy.
For $U$, we used looser thresholds for compression and the identification of zero and near-identical terms to accommodate finite-difference errors.
Residual errors can nevertheless hinder simplification and increase the number of retained terms.
The more accurate evaluation of the $G$-matrix permits tighter thresholds.
Reduced accuracy near coordinate singularities introduces an additional dependence on the coordinate grids, particularly for $U$, whose term count may vary slightly with the grid.

For comparison, the maximum term counts for formaldehyde in user-defined coordinates are 14, 6, and 14 for $G^{(\mathrm{vib})}$, $G^{(\mathrm{rovib})}$, and $G^{(\mathrm{rot})}$, respectively.
These match the analytical thioformaldehyde results in the same coordinate representation, given in the Appendix of \refcite{Mellor_MNRAS520_2023}.
For $U$, however, the numerical formaldehyde construction yields 104 terms, compared with 34 in the analytical thioformaldehyde expression.

A broader collection of examples and validation tests is provided in the public repository.
Here we restrict the discussion to representative applications illustrating three aspects: convergence of truncated \emph{N}-mode expansion, the behavior of the $G$-matrix along the large-amplitude coordinate, and the explicit tracing of coordinate singularities.

\begin{figure*}
\centering
\includegraphics[width=\linewidth]{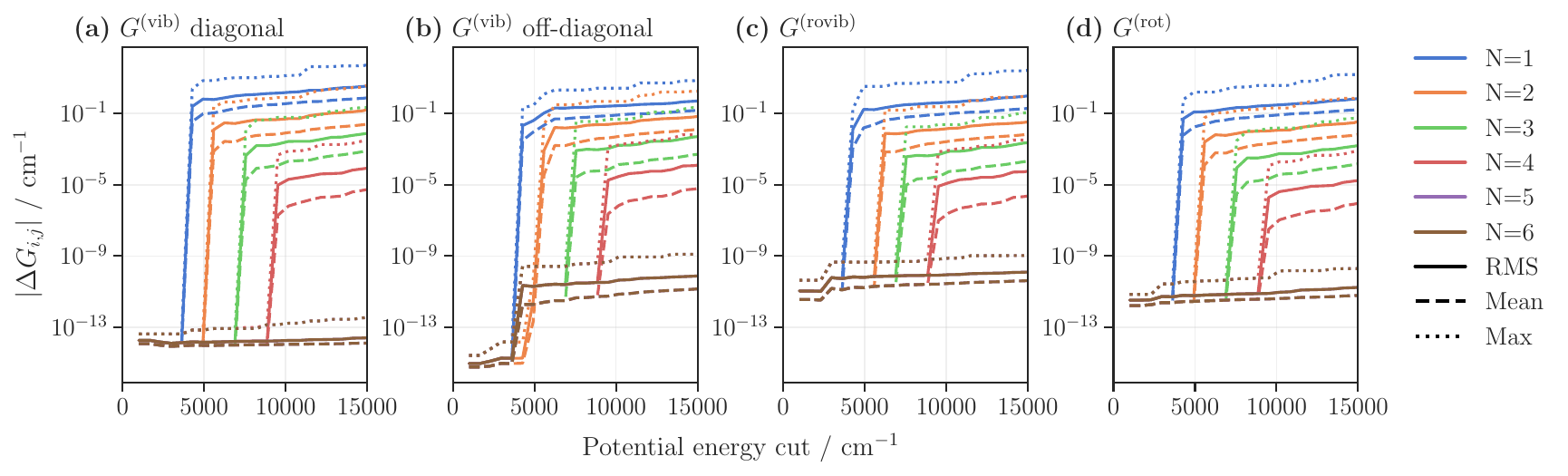}
\caption{
Convergence of the KEO with respect to the \emph{N}-mode expansion for H$_2$CO in user-defined valence coordinates.
Errors for $N=1\ldots6$ are shown as functions of the potential-energy cutoff.
The root-mean-square (RMS), mean absolute (Mean), and maximum absolute (Max) deviations from the untruncated KEO are shown for (a) diagonal and (b) off-diagonal elements of the vibrational $G$-matrix, (c) rovibrational $G$-matrix elements, and (d) pure rotational $G$-matrix elements.
The $N=6$ expansion includes all six internal coordinates and reproduces the untruncated representation.
}\label{fig:h2co_nmode}
\end{figure*}

\autoref{fig:h2co_nmode} shows the convergence of the \emph{N}-mode expansion for the vibrational, rovibrational, and rotational $G$-matrix elements of H$_2$CO in user-defined valence coordinates described above.
The RMS, mean absolute, and maximum absolute deviations from the numerical reference values, evaluated over all elements of the respective $G$-matrix, are shown as functions of the potential energy cutoff defining the sampled configuration space.
As expected, the errors increase as higher-energy geometries are included, but decrease rapidly with increasing $N$.

Already the two-mode expansion ($N=2$) reproduces all parts of the $G$-matrix to better than 0.1~$\mathrm{cm^{-1}}$ over the energy range considered.
Increasing the expansion up to $N=3$ and $N=4$ reduces the errors by several orders of magnitude.
The $N=5$ and $N=6$ results coincide to numerical precision and reproduce the untruncated SOP representation.
This indicates that, for the present six-dimensional valence coordinate representation of H$_2$CO, the $G$-matrix contains no nonzero six-mode contribution, which agrees with an analytically derived KEO in~\refcite{Mellor_MNRAS520_2023}.

\begin{figure}
\centering
\includegraphics[width=\linewidth]{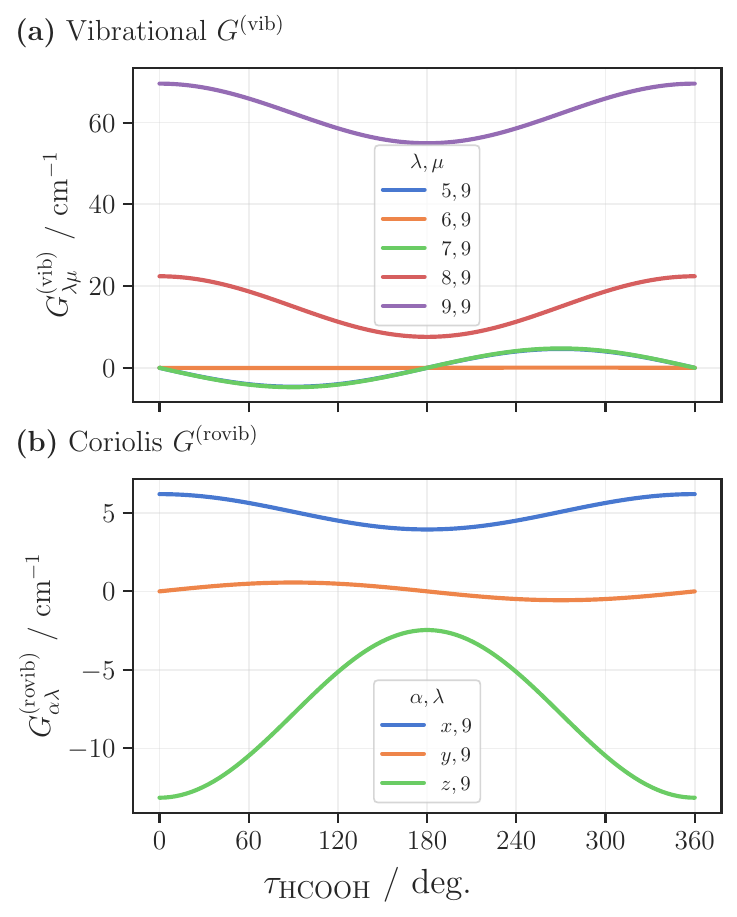}
\caption{
Dependence of selected vibrational and rovibrational $G$-matrix elements of formic acid (HCOOH) on the torsional angle $\tau$.
(a) Vibrational elements $G_{\lambda 9}^{(\mathrm{vib})}$ for $\lambda=5\ldots9$, corresponding to the angular coordinates $\angle\mathrm{O{-}C{=}O}$, $\angle\mathrm{H{-}C{=}O}$, and $\angle\mathrm{H{-}O{-}C}$, and the dihedral coordinates $\angle\mathrm{H{-}C{=}O{-}O}$ and $\angle\mathrm{H{-}O{-}C{=}O}\equiv\tau$.
(b) Rovibrational (Coriolis) elements $G_{\alpha 9}^{(\mathrm{rovib})}$, with $\alpha=x,y,z$, associated with the torsional coordinate $\tau$.
}\label{fig:hcooh}
\end{figure}

\autoref{fig:hcooh} shows the dependence of selected vibrational and rovibrational $G$-matrix elements of formic acid (HCOOH) on the torsional coordinate $\tau$.
Only elements involving $\tau$ are shown.
The PES of HCOOH has two nonequivalent planar minima, corresponding to the \emph{cis} and \emph{trans} configurations at $\tau=0^\circ$ and $180^\circ$, respectively.\cite{Dinu_PCCP28_19068}
In contrast, the $G$-matrix elements exhibit simpler and smooth dependence on $\tau$.
The elements are either symmetric or antisymmetric about $\tau=180^\circ$, with the latter changing sign at the \emph{trans} configuration.
Several couplings remain small throughout the torsional range, while the dominant elements show an approximately sinusoidal variation.
Thus, despite the large-amplitude torsional motion, the corresponding coordinate dependence of the KEO remains comparatively simple.

\begin{figure}
\centering
\includegraphics[width=\linewidth]{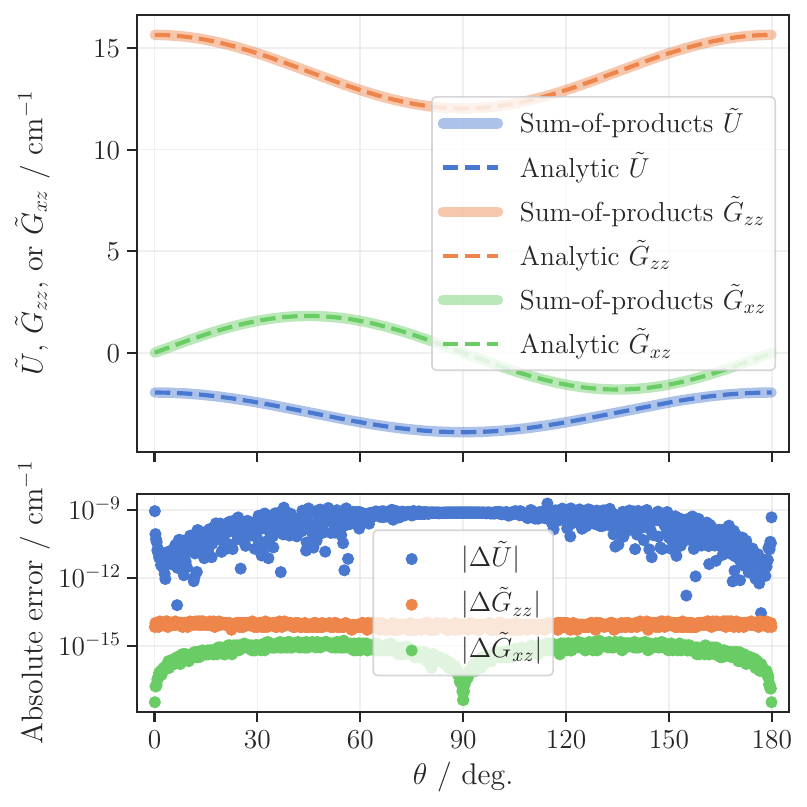}
\caption{
Comparison of SOP and analytical results for the regularized pseudopotential and rotational $G$-matrix elements of HCN in Jacobi coordinates as functions of the bending angle $\theta$.
The singularities at the linear geometries, $\theta=0^\circ$ and $180^\circ$, are removed by plotting $\tilde U=U\sin^2\theta$, $\tilde G_{zz}=G_{zz}^{(\mathrm{rot})}\sin^2\theta$, and $\tilde G_{xz}=G_{xz}^{(\mathrm{rot})}\sin^2\theta$.
The lower panel shows the corresponding absolute deviations of the SOP results from the analytical expressions.
}\label{fig:hcn}
\end{figure}

We next consider the tracing of coordinate singularities in the SOP KEO of HCN expressed in Jacobi coordinates $R$, $r$, and $\theta$, using the Wilson normalization with vibrational volume element $d\tau=dR\,dr\,d\theta$.
Here, $r$ is the C--N bond length, $R$ is the distance from the center of mass of CN to the H atom, and $\theta$ is the angle between the corresponding Jacobi vectors.
The nonzero pseudopotential $U$ arises from the wavefunction rescaling associated with this normalization.
The pseudopotential $U$ and rotational $G$-matrix elements become singular at $\theta=0^\circ$ and $180^\circ$, corresponding to the two collinear HCN/HNC arrangements.
Analytical expressions show that these singularities arise from inverse first and second powers of $\sin\theta$.

The singularity-tracing procedure described in~\autoref{sec:singular} identifies a protected $\sin^{-2}\theta$ factor in both $U$ and $G_{zz}^{(\mathrm{rot})}$.
For the pseudopotential, the resulting SOP contains one regular and one singular contribution, $U=u_1+u_2\sin^{-2}\theta$, while the rotational element has the form $G_{zz}^{(\mathrm{rot})}=g_1\sin^{-2}\theta$.
Here $u_1$, $u_2$, and $g_1$ denote regular numerical SOP factors.
In the internal implementation, where $q_0=R$, $q_1=r$, and $q_2=\theta$, the singular factor is stored as the protected signature
\begin{center}
\mintinline{python}{((2, "sin", -2.0),)}
\end{center}

The element $G_{xz}^{(\mathrm{rot})}$ illustrates a limitation of the present tracing scheme.
Its analytical expression contains a $\sin^{-1}\theta$ singularity, whereas SOP propagation identifies a $\sin^{-2}\theta$ protected factor.
The additional inverse power is canceled in the associated numerical factor.
Thus, the complete SOP retains the correct angular dependence at nonsingular geometries, but its protected metadata overstates the order of the singularity.
This is precisely the type of artificial singular factor discussed in~\autoref{sec:singular} and motivates development of a more complete treatment of cancellations between protected and numerical factors.

To test the numerical factors independently of the explicit singularities, \autoref{fig:hcn} compares the regularized quantities $\tilde U=U\sin^2\theta=u_1\sin^2\theta+u_2$, $\tilde G_{zz}=G_{zz}^{(\mathrm{rot})}\sin^2\theta$, and $\tilde G_{xz}=G_{xz}^{(\mathrm{rot})}\sin^2\theta$ with their analytical counterparts.
The SOP and analytical curves are indistinguishable on the scale of the upper panel, including at the linear configurations.
The absolute deviations shown in the lower panel remain very small throughout the full angular range, confirming that the regular numerical factors accompanying the protected singular terms are represented accurately

\begin{figure}
\centering
\includegraphics[width=\linewidth]{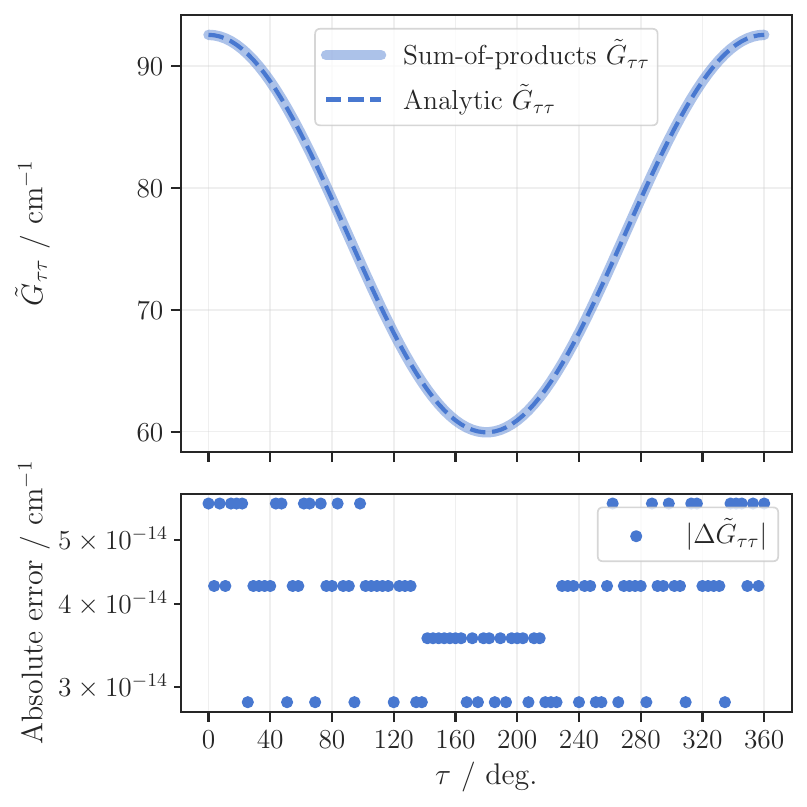}
\caption{
Comparison of SOP and analytical results for the regularized vibrational $G$-matrix element associated with torsional motion in acetylene, C$_2$H$_2$ (equivalently, H$_2$O$_2$), as a function of the torsional angle $\tau$.
The two valence angles $\alpha_1$ and $\alpha_2$ are fixed near their linear geometries at $179.99^\circ$.
For $G_{\tau\tau}^{(\text{vib})}=g_1\sin^{-2}\alpha_1+g_2\sin^{-2}\alpha_2+g_3\sin^{-1}\alpha_1\sin^{-1}\alpha_2$, the regularized quantity $\tilde G_{\tau\tau}=g_1+g_2+g_3$ is shown.
The lower panel gives the absolute deviation of the SOP result from the analytical expression.
}\label{fig:hcch}
\end{figure}

In the preceding example, the singularity arises from rotational motion.
Rotation about a molecular axis becomes ill-defined as HCN approaches a linear geometry.
We now consider a different case, in which the singularity occurs within the vibrational coordinate system.
For a four-atom chain described by two valence angles, $\alpha_1$ and $\alpha_2$, and a torsional angle $\tau$, the latter becomes undefined when either valence angle approaches $180^\circ$.
Acetylene provides a limiting example in which both angles are linear, while in H$_2$O$_2$ and related molecules such as HOPO\cite{Erfort_JCP17_174306} the same singularity is encountered when a bending coordinate approaches linearity.
The treatment of~\refcite{Chubb_JCP149_2018} shows that the corresponding torsional wavefunction must satisfy cusp conditions at these singular geometries.
Although such configurations may lie high in energy for H$_2$O$_2$ and related molecules, incorporating the correct cusp behavior can significantly improve basis set convergence for coupled torsional and bending states.

The singularity-tracing procedure identifies three protected factors in the SOP representation of $G_{\tau\tau}^{(\mathrm{vib})}$: $\sin^{-2}\alpha_1$, $\sin^{-2}\alpha_2$, and $\sin^{-1}\alpha_1\sin^{-1}\alpha_2$, giving
$G_{\tau\tau}^{(\mathrm{vib})}=g_1\sin^{-2}\alpha_1+g_2\sin^{-2}\alpha_2+g_3\sin^{-1}\alpha_1\sin^{-1}\alpha_2$.
Here $g_1$, $g_2$, and $g_3$ are regular numerical SOP factors.
In the internal representation, where $q_3=\alpha_1$ and $q_4=\alpha_2$, the corresponding protected signatures are
\begin{center}
    \mintinline{python}{(3, 'sin', -2.0), (4, 'sin', -2.0),}
    \mintinline{python}{((3, 'sin', -1.0), (4, 'sin', -1.0))}
\end{center}

To test the regular numerical factors independently of the singular prefactors, \autoref{fig:hcch} compares $\tilde G_{\tau\tau}=g_1+g_2+g_3$ with the analytical result of \refcite{Yurchenko_C2H2_private} as a function of $\tau$, with both valence angles fixed at linearity.
The SOP and analytical curves are indistinguishable on the scale of the upper panel, with absolute deviations remaining on the order of $10^{-14}$~$\mathrm{cm}^{-1}$ across the entire torsional range.
This agreement shows that SOP propagation accurately represents the regular numerical factors accompanying the analytically protected singularities.

\section{Conclusions}

We presented a method for constructing molecular KEOs directly in numerical SOP form, retaining the algebraic accuracy of symbolic derivation without Taylor expansions or multidimensional fitting.
The method propagates SOP objects through the internal-to-Cartesian coordinate transformation and uses geometry-aware reverse-mode differentiation of the Cartesian-to-internal transformation to obtain the derivatives required for the $G$-matrix.
The pseudopotential is constructed from derivatives of the resulting SOP factors.
Tests on several molecules and coordinate systems demonstrate excellent agreement with results of numerical calculations on grids.

The method also enables direct construction of truncated \emph{N}-mode representations and automatic tracing of coordinate singularities, which are retained as protected analytical factors.
The resulting operators can be used directly in variational calculations without further conversion or stored in a portable format for use by other programs.

The present implementation relies on coordinate transformations that admit finite SOP representations.
A natural extension is to combine exact SOP propagation with low-rank approximations for intermediate quantities that do not satisfy this requirement.
Such an approach would retain exact algebraic operations wherever possible while extending the method to a wider range of molecular coordinate systems.

\section{Data availability}
The data supporting the findings of this study are available within the article and through the following repository: \url{https://github.com/robochimps/keosop}.

\section{Code availability}
The \texttt{keosop} package developed in this work is available at: \url{https://github.com/robochimps/keosop}.

\section{Acknowledgements}
We thank @Robochimps team - Yahya Saleh, Álvaro Fernández Corral, and Emil Vogt - for carefully reading the manuscript and providing helpful comments and suggestions.
Financial support by the Deutsche Forschungsgemeinschaft (DFG) (projects Ra~656/33-1 and YA~610/5-1) is kindly acknowledged.

\bibliography{literature}
\end{document}